\documentclass[
  aps,
  prd,
  amsmath,
  amssymb,
  reprint,
  superscriptaddress,
  nofootinbib,
  floatfix
]{revtex4-2}

\usepackage[dvipsnames]{xcolor}
\usepackage{graphicx}
\usepackage{booktabs}
\usepackage{bm}
\usepackage{bbm}
\usepackage{hyperref}
\usepackage[capitalise,noabbrev,nameinlink]{cleveref}
\usepackage{orcidlink}
\usepackage{soul}

\hypersetup{
  colorlinks=true,
  citecolor=blue,
  linkcolor=blue,
  urlcolor=blue
}

\graphicspath{{./}}
\Crefname{equation}{Eq.}{Eqs.}

\newcommand{\Lag}{\mathcal{L}}
\newcommand{\MeV}{\,\mathrm{MeV}}

\newcommand{\Msun}{M_{\odot}}

\definecolor{amethyst}{rgb}{0.6, 0.4, 0.8}

\begin{document}

\title{Self-bound quark stars in the Chiral Mean-Field model}

\author{Mateus Reinke Pelicer\,\orcidlink{0000-0002-2189-706X}}
\affiliation{University of Illinois Urbana-Champaign, Urbana, IL 61801, USA}
\author{Owen Karl\,\orcidlink{0009-0001-7719-7660}}
\affiliation{Department of Physics, Kent State University, Kent, OH 44243, USA}
\author{Veronica Dexheimer\,\orcidlink{0000-0001-5578-2626}}
\affiliation{Department of Physics, Kent State University, Kent, OH 44243, USA}
\affiliation{CERCA/ISO, Department of Physics, Case Western Reserve University, Cleveland, Ohio 44106, USA}

\date{\today}

\begin{abstract}
We study self-bound three-flavor quark matter and quark stars using, for the first time, only the quark sector of the Chiral Mean Field (CMF) model. We write the scalar and vector
quark--meson couplings in terms of flavor-singlet and flavor-octet directions and map them to the physical $\sigma$, $\zeta$, $\delta$, $\omega$, $\phi$,
and $\rho$ mean fields. Vacuum constituent quark masses are used to constrain the scalar sector. The quartic interaction changes the surface energies by only a few MeV over the range considered. We then determine whether the vector couplings can make $uds$ matter absolutely stable while keeping $ud$ matter above the nuclear reference energy and supporting the mass of
PSR J0740+6620. Viable solutions indicate the difference between constituent quark masses $M_s-M_u=80$--$201\MeV$, showing that self-binding does not require nearly degenerate light and strange vacuum
constituent masses. At ideal vector mixing, the equations of state that satisfy the stellar mass and tidal constraints yield $M_{\max}=1.95$--$2.34\,\Msun$ and $R_{1.4}=10.8$--$12.1\,\mathrm{km}$. The quartic interaction changes the surface energies by only a few MeV over the range considered, while nonideal vector directions widen the stability window at the cost of high-density stiffness. All calculations use the open-source \texttt{CMF++} implementation through the MUSES Calculation Engine.
\end{abstract}

\maketitle

\section{Introduction}
\label{sec:introduction}

Compact stars allow us to study strongly interacting matter at densities beyond those accessible in current terrestrial experiments.  Their measured
properties provide important constraints on the equation of state (EoS) of cold, dense matter~\cite{MUSES:2023hyz}. In particular, the Shapiro-delay measurement of PSR J0740+6620, $M = 2.08\pm0.07\,\Msun$, provides a lower bound on the maximum mass supported by a viable EoS~\cite{Fonseca:2021wxt}. A significantly larger mass has been inferred for the black-widow pulsar PSR J0952--0607, with $M=2.35\pm0.17\,\Msun$, although this result is more sensitive to the modeling of radiation in the companion~\cite{Romani:2022jhd,Romani:2025ytn}.  Independently, the gravitational-wave signal from GW170817 constrains the tidal response of compact stars and disfavors EoSs with large radii and tidal deformabilities~\cite{LIGOScientific:2018cki}. 

These observations strongly constrain the EoS stiffness, but they do not uniquely determine the star's composition.  Hadronic, hybrid, and (for large stellar masses) quark-matter EoSs can produce similar mass--radius relations~\cite{Alford:2004pf}.  Additional observables, such as oscillation modes and thermal evolution, may help us break this degeneracy~\cite{Jaikumar:2021jbw,Zhao:2025pgx,Orsaria:2019ftf,Negreiros_2012,Page:2000wt,Blaschke:2005dc}.  To determine how viable each scenario is, one must first develop microscopic models that allow for thermodynamic stability, while fulfilling established astrophysical constraints. 

A particularly interesting possibility is that bulk strange quark matter is the ground state of strongly interacting matter. According to the
Bodmer--Witten hypothesis, electrically neutral, beta-equilibrated matter containing up, down, and strange quarks may have a lower energy per baryon than
ordinary nuclear matter~\cite{Bodmer:1971we,Witten:1984rs,Farhi:1984qu}. Such matter is self-bound by the strong interaction and can form a strange quark star with a finite surface density at zero pressure~\cite{Itoh:1970uw,Alcock:1986hz,Haensel:1986qb,Madsen:1998uh}.

For homogeneous bulk matter, absolute stability of strange quark matter requires three-flavor matter to lie below the conventional nuclear reference
energy. The observed stability of ordinary nuclei additionally requires two-flavor quark matter to remain above that reference. We therefore impose \begin{equation}
    \left.\frac{E}{A}\right|_{uds,P=0}
    < E_{\mathrm{nuc}},
    \qquad
    \left.\frac{E}{A}\right|_{ud,P=0}
    > E_{\mathrm{nuc}},
    \label{eq:bodmer_witten}
\end{equation}
where $E/A$ is the energy per baryon and $P$ is the pressure. We adopt the conventional reference value $E_{\mathrm{nuc}}=930\MeV$. We refer to the simultaneous fulfillment of these inequalities as the Bodmer--Witten stability window.

This stability window can be readily satisfied in phenomenological bag models~\cite{Farhi:1984qu}, but it is considerably more difficult to realize it in models with dynamical chiral symmetry breaking. In vacuum-calibrated NJL models, the strange quark can retain a large dynamical mass at the densities relevant to the stability minimum, suppressing the strange-quark population and raising the energy of the three-flavor phase~\cite{Buballa:1998pr,Buballa:2003qv,Klahn:2015mfa}.
Buballa and Oertel found no absolutely stable strange quark matter after realistic current quark masses were introduced, while Ratti found no stable strangelets for three standard NJL parameter sets, with or without vector interactions~\cite{Buballa:1998pr,Ratti:2002sh}. An early chiral $\mathrm{SU}(3)$ quark mean field calculation likewise found no beta-equilibrated strange matter stable against hadron emission and showed that vector-meson interactions further destabilize the strange phase~\cite{Wang:2002pza}. It was pointed that the problem could be associated with the lack of a confinement mechanism~\cite{Drago:2001nq,Dondi:2016yjl}.

This produces an important tension for strange-star models. Vector interactions can stiffen the high-density EoS and increase the maximum stellar mass, but they also tend to raise the zero-pressure energy per baryon and thereby reduce the region of absolute stability. This competition has been demonstrated in the $\mathrm{SU}(3)$ quark--meson model~\cite{Zacchi:2015lwa} and in Polyakov chiral quark mean field calculations~\cite{Kumari:2021tik}. Stability windows and stellar properties have also been studied using density-dependent quark masses and vector-extended bag models~\cite{Torres:2012xv,Backes:2020fyw,Lopes:2020btp,daSilva:2023okq}. In particular, explicit comparisons of interacting $ud$ and $uds$ matter show that their stability ordering is sensitive to the confinement prescription and to the flavor structure of the interaction~\cite{Yuan:2022dxb}.

The flavor structure of the vector interaction can be as important as its overall strength. In the NJL model, previous studies have compared
flavor-dependent and flavor-independent vector interactions, including an independent vector-isovector channel~\cite{Chu:2016ixv}. Vector MIT bag-model
calculations have instead resolved the interaction into explicit $\omega$, $\rho$, and $\phi$ channels and considered different quartic vector
self-interactions~\cite{Wadhwa:2025mae}. In the present model, these  channels cannot be varied independently while preserving chiral symmetry. Here the scalar and vector quark--meson couplings are constructed from flavor-singlet and flavor-octet interactions, while the nonlinear vector sector is controlled by a single quartic coupling $g_4$ multiplying the invariant $[\operatorname{Tr}(V)]^4$. Determining whether this constrained flavor structure can separate the zero-pressure energies of two- and three-flavor matter sufficiently to satisfy the Bodmer--Witten conditions is one of the central questions of this work.

We address this question for the first time using the quark sector of the Chiral Mean Field (CMF) model. The CMF model is a relativistic mean field theory based on a
nonlinear realization of $\mathrm{SU}(3)_L\times\mathrm{SU}(3)_R$ chiral symmetry ~\cite{Papazoglou:1997uw,Papazoglou:1998vr,Dexheimer:2008ax,Dexheimer:2009hi,Motornenko:2019arp}. Its scalar fields generate the constituent fermion masses, whereas its vector fields provide density-dependent repulsion. In the full CMF model, hadronic and quark degrees of freedom and a deconfinement order parameter provide a unified description of different phases of strongly interacting matter. Here we deliberately retain only the quark sector. 

We first constrain the scalar couplings through the vacuum constituent quark masses and determine which of them produce self-bound matter without vector
interactions. At $g_4=0$, eliminating the linear vector fields gives a non-negative contribution to the energy, so the vector-free calculation provides a lower bound on the energy per baryon. We then introduce the vector interaction and identify the couplings that satisfy the Bodmer--Witten conditions together with mechanical stability, causality, and the astrophysical constraints. For the accepted EoSs, we calculate strange-star mass--radius sequences and tidal deformabilities.

The paper is organized as follows.  In ~\cref{sec:formalism}, we introduce the CMF quark-sector Lagrangian and derive the mapping between the singlet--octet and physical quark--meson couplings. \Cref{sec:methods} describes the parameter search and the thermodynamic and astrophysical acceptance criteria. The resulting scalar regions, vector-coupling neighborhoods, and stellar sequences are presented in \cref{sec:results}. We summarize our conclusions in ~\cref{sec:conclusions}.

\section{Formalism}
\label{sec:formalism}

\subsection{The quark sector}
\label{sec:mean_field}

The CMF model~\cite{Dexheimer:2008ax,Dexheimer:2009hi} is based on a nonlinear realization of chiral $\mathrm{SU}(3)_L\times\mathrm{SU}(3)_R$ symmetry~\cite{Weinberg:1968de,Papazoglou:1998vr}.
In the chiral limit, the nonzero vacuum expectation values of the scalar fields spontaneously break the chiral symmetry to $\mathrm{SU}(3)_V$, while the quark bare mass terms and the mesonic explicit-symmetry-breaking terms break chiral symmetry explicitly.  We consider cold, homogeneous, and isotropic matter in the mean-field and no-sea approximations.  The non-vanishing fields are the scalar fields $\sigma$, $\zeta$, and $\delta$, the
dilaton field $\chi$, and the time components of the vector fields $\omega$, $\phi$, and $\rho$.

For $q=(u,d,s)^T$, the quark Lagrangian in this approximation is
\begin{equation}
\begin{split}
 \Lag_q = \sum_{i=u,d,s}\bar q_i\big[&i\gamma_\mu\partial^\mu
 -g_{i\sigma}\sigma-g_{i\zeta}\zeta-g_{i\delta}\delta\\
 &-\gamma_0(g_{i\omega}\omega+g_{i\phi}\phi+g_{i\rho}\rho)\big]q_i,
\end{split}
\label{eq:quark_lagrangian}
\end{equation}
where $g_{ij}$ are the quark-meson couplings. The scalar interactions define the effective masses
\begin{equation}
 m_i^*=m_i^0+g_{i\sigma}\sigma+g_{i\zeta}\zeta+g_{i\delta}\delta,
 \label{eq:effective_mass}
\end{equation}
while the vector interactions shift the chemical potentials,
\begin{equation}
 \mu_i^*=\mu_i-g_{i\omega}\omega-g_{i\phi}\phi-g_{i\rho}\rho.
 \label{eq:effective_chemical_potential}
\end{equation}
The bare chemical potential of species $i$ is
\begin{equation}
 \mu_i=B_i\mu_B+Q_i\mu_Q+S_i\mu_S,
 \label{eq:charge_chemical_potential}
\end{equation}
where $B_i$, $Q_i$, and $S_i$ denote baryon number, electric charge, and
strangeness. 

For the bare quark masses, we define the strangeness direction
$\mathcal{S}=\operatorname{diag}(0,0,1)$. The corresponding mass matrix gives
\begin{equation}
    \mathcal{L}_m =-m_0^s \bar q \mathcal{S} q,
    \label{eq:bare_mass_lagrangian}
\end{equation}
so that only the strange quark receives a bare-mass contribution. We take
$m_0^s=95\MeV$, close to the PDG value of $93.5\MeV$
~\cite{ParticleDataGroup:2024cfk}, and set $m_0^u=m_0^d=0$.

\subsection{Flavor structure of the quark--meson couplings}
\label{sec:flavor_structure}

We take the singlet generator to be $\lambda_0=\sqrt{2/3}\,\mathbbm{1}$
and the octet generators to be the usual Gell-Mann matrices $\lambda_a$, with
$a=1,\ldots,8$. We write the factor $1/\sqrt{2}$ in the meson matrices
explicitly. In the singlet--octet basis, the neutral scalar interaction is
\begin{equation}
 \Lag_{qS}=-\bar q\left[
 \frac{g_{1S}^q}{\sqrt{2}}\lambda_0S_0+
 \frac{g_{8S}^q}{\sqrt{2}}(\lambda_8S_8+\lambda_3\delta)
 \right]q.
 \label{eq:singlet_octet_scalar}
\end{equation}
The vector interaction has the same flavor structure, with
$S_a\rightarrow v_a$ and an additional $\gamma_0$ in homogeneous matter.

The CMF fields $\sigma$, $\zeta$, $\omega$, and $\phi$ are kept in the fixed
physical basis used by the mesonic potential. We introduce the angles
$\theta_S$ and $\theta_V$ only to parameterize the orientation of the
quark--meson couplings between the singlet and octet flavor directions. They
are therefore coupling-mixing angles, not independent rotations of the full
mesonic Lagrangian or of the physical scalar- and vector-meson mass
eigenstates. With this convention, the physical scalar couplings are
\begin{align}
&g_{u\sigma}=g_{d\sigma}
 =\frac{g_{1S}^q}{\sqrt{3}}\cos\theta_S
 +\frac{g_{8S}^q}{\sqrt{6}}\sin\theta_S,
 \label{eq:gudsigma}\\
&g_{u\zeta}=g_{d\zeta}
 =-\frac{g_{1S}^q}{\sqrt{3}}\sin\theta_S
 +\frac{g_{8S}^q}{\sqrt{6}}\cos\theta_S,\\
&g_{s\sigma}
 =\frac{g_{1S}^q}{\sqrt{3}}\cos\theta_S
 -\frac{2g_{8S}^q}{\sqrt{6}}\sin\theta_S,\\
&g_{s\zeta}
 =-\frac{g_{1S}^q}{\sqrt{3}}\sin\theta_S
 -\frac{2g_{8S}^q}{\sqrt{6}}\cos\theta_S,
 \label{eq:gszeta}\\
&g_{u\delta}=-g_{d\delta}=\frac{g_{8S}^q}{\sqrt{2}}, \\
&g_{s\delta}=0.
 \label{eq:gdelta}
\end{align}
Similarly, the vector couplings are
\begin{align}
&g_{u\omega}=g_{d\omega}
 =\frac{g_{1V}^q}{\sqrt{3}}\cos\theta_V
 +\frac{g_{8V}^q}{\sqrt{6}}\sin\theta_V,\\
&g_{u\phi}=g_{d\phi}
 =-\frac{g_{1V}^q}{\sqrt{3}}\sin\theta_V
 +\frac{g_{8V}^q}{\sqrt{6}}\cos\theta_V,\\
&g_{s\omega}
 =\frac{g_{1V}^q}{\sqrt{3}}\cos\theta_V
 -\frac{2g_{8V}^q}{\sqrt{6}}\sin\theta_V,\\
&g_{s\phi}
 =-\frac{g_{1V}^q}{\sqrt{3}}\sin\theta_V
 -\frac{2g_{8V}^q}{\sqrt{6}}\cos\theta_V,\\
&g_{u\rho}=-g_{d\rho}=\frac{g_{8V}^q}{\sqrt{2}},\\
&g_{s\rho}=0.
 \label{eq:grho}
\end{align}

The singlet and octet quark--vector coupling strengths are parametrized as
\begin{align}
  g_{1V}^q &= g_{q}^V\cos\alpha_V, &
  g_{8V}^q &= g_{q}^V\sin\alpha_V,
  \label{eq:vector_polar_couplings}
\end{align}
such that $g_{q}^V$ sets the overall quark--vector coupling strength, while $\alpha_V$ determines its singlet--octet composition. The angle $\theta_V$
controls the mixing between the singlet--octet meson basis and the physical vector fields.
The ideal-mixing vector direction used as a reference in the numerical search
is
\begin{equation}
 \alpha_V=\frac{\pi}{4},
 \qquad
 \theta_V=\arctan\left(\frac{1}{\sqrt{2}}\right).
 \label{eq:ideal_vector_direction}
\end{equation}
which implies $g_{1V}^q = g_{8V}^q$. It gives
\begin{align}
 &g_{u\phi}=g_{d\phi}=g_{s\omega}=0,\\
 &g_{s\phi}=-\sqrt{2}\,g_{u\omega},\\
 &g_{u\rho}=-g_{d\rho}=g_{u\omega}.
 \label{eq:ideal_vector_couplings}
\end{align}

\subsection{Mesonic potential and mean-field equations}
\label{sec:mesonic_interactions}

With a dynamical dilaton, the scalar self-interaction is
\begin{equation}
\begin{split}
\Lag_{\mathrm{scal}}={}&-\frac{k_0\chi^2}{2}
 (\sigma^2+\zeta^2+\delta^2)
 +k_1(\sigma^2+\zeta^2+\delta^2)^2\\
&+k_2\left[\frac{\sigma^4+\delta^4}{2}+\zeta^4
 +3\sigma^2\delta^2\right]
 +k_3\chi(\sigma^2-\delta^2)\zeta\\
&-k_4\chi^4
 +\frac{\chi^4}{4}\ln\left(\frac{\chi^4}{\chi_0^4}\right)
 +\frac{\epsilon\chi^4}{3}
 \ln\left[\frac{(\sigma^2-\delta^2)\zeta}
 {\sigma_0^2\zeta_0}\right].
\end{split}
\label{eq:scalar_lagrangian}
\end{equation}
The vacuum condensates are
\begin{equation}
 \sigma_0=-f_\pi,
 \qquad
 \zeta_0=\frac{f_\pi}{\sqrt{2}}-\sqrt{2}f_K.
 \label{eq:vacuum_condensates}
\end{equation}
For $f_\pi=93.3\MeV$ and $f_K=122\MeV$, these give
$\sigma_0=-93.3\MeV$ and $\zeta_0\simeq-106.56\MeV$.

The vector matrix in the mean-field approximation is
\begin{equation}
 V=\operatorname{diag}\left(
 \frac{\omega+\rho}{\sqrt{2}},
 \frac{\omega-\rho}{\sqrt{2}},\phi\right).
 \label{eq:vector_matrix}
\end{equation}
We use the C4 vector self-interaction~\cite{Papazoglou:1998vr,Dexheimer:2015qha}.  In a form that makes its flavor
structure explicit, the vector Lagrangian is
\begin{equation}
\begin{split}
\Lag_{\mathrm{vec}}={}&\frac{1}{2}
 \frac{\chi^2}{\chi_0^2}
 (m_\omega^2\omega^2+m_\phi^2\phi^2+m_\rho^2\rho^2)
 +\frac{g_4}{4}[\operatorname{Tr}(V)]^4\\
={}&\frac{1}{2}\frac{\chi^2}{\chi_0^2}
 (m_\omega^2\omega^2+m_\phi^2\phi^2+m_\rho^2\rho^2)
 +g_4\left(\omega+\frac{\phi}{\sqrt{2}}\right)^4.
\end{split}
\label{eq:vector_lagrangian}
\end{equation}
Thus $\rho$ does not enter the quartic interaction, because its two diagonal
contributions cancel in $\operatorname{Tr}(V)$. We lift the degeneracy of the
vector masses through the field renormalization of Ref.~\cite{Kumar:2024owe},
\begin{equation}
 (m_\omega,m_\phi,m_\rho)
 =(770.87,1007.77,770.87)\MeV.
 \label{eq:vector_masses}
\end{equation}
The quadratic vector sector is expressed in terms of the canonically renormalized fields. Applying the same redefinition beyond this order would
generate higher-order scalar--vector interactions, schematically of order $S^2V^4$. Because the present mesonic Lagrangian is truncated at fourth order in the fields, we omit these induced sixth-order terms and retain the leading C4 interaction in the unrenormalized convention of Ref.~\cite{Papazoglou:1998vr}. We refer to this CMF parametrization as RC4. More general quartic vector sectors have recently been considered in Bayesian calibrations of the CMF model~\cite{Malik:2024qjw,Legred:2026cre}.

The explicit chiral-symmetry-breaking term is
\begin{equation}
 \Lag_{\mathrm{esb}}=-\frac{\chi^2}{\chi_0^2}\left[m_\pi^2f_\pi\sigma+
 \left(\sqrt{2}m_K^2f_K-\frac{m_\pi^2f_\pi}{\sqrt{2}}\right)\zeta
 \right].
 \label{eq:esb_lagrangian}
\end{equation}
We write
$\Lag_{\mathrm{mes}}=\Lag_{\mathrm{scal}}+\Lag_{\mathrm{vec}}+ \Lag_{\mathrm{esb}}$ 
and subtract its vacuum value from all thermodynamic quantities.

The mean-fields are obtained by requiring the grand potential to be stationary,
\begin{equation}
 \frac{\partial\Omega}{\partial M}=0,
 \qquad M\in\{\sigma,\zeta,\delta,\chi,\omega,\phi,\rho\}.
 \label{eq:field_stationarity}
\end{equation}
The explicit algebraic equations follow by differentiating the thermodynamic potential with respect to each field.  The numerical procedure is described
in Refs.~\cite{ReinkePelicer:2026vxt,Cruz-Camacho:2024odu}.  We retain all solutions while locating phase boundaries, but use only the stable physical branch to build the stellar EoS.

\subsection{Zero-temperature thermodynamics}
\label{sec:thermodynamics}

For an occupied quark state at zero temperature,
\begin{equation}
 \mu_i^*=\sqrt{k_{F,i}^2+m_i^{*2}},
 \label{eq:fermi_surface}
\end{equation}
where $k_{F,i}$ is the Fermi momentum and the spin--color degeneracy is $\gamma_i=6$ for quarks. The number and scalar densities of each quark flavor are
\begin{align}
 n_i&=\frac{\gamma_i k_{F,i}^3}{6\pi^2},
 \label{eq:number_density}\\
 n_{\mathrm{sc},i}&=\frac{\gamma_i m_i^*}{4\pi^2}
 \left[k_{F,i}\mu_i^*-m_i^{*2}
 \ln\left(\frac{k_{F,i}+\mu_i^*}{m_i^*}\right)\right],
 \label{eq:densities}
\end{align}
while the free-Fermi gas contributions to the energy density and pressure can be written as
\begin{equation}
\begin{split}
 \varepsilon_i=\frac{\gamma_i}{2\pi^2}\bigg[&
 \left(\frac{m_i^{*2}k_{F,i}}{8}+\frac{k_{F,i}^3}{4}\right)\mu_i^*\\
 &-\frac{m_i^{*4}}{8}
 \ln\left(\frac{k_{F,i}+\mu_i^*}{m_i^*}\right)\bigg],
\end{split}
\label{eq:fermion_energy}
\end{equation}
\begin{equation}
\begin{split}
 P_i=\frac{\gamma_i}{6\pi^2}\bigg[&
 \left(\frac{k_{F,i}^3}{4}-\frac{3m_i^{*2}k_{F,i}}{8}\right)\mu_i^*\\
 &+\frac{3m_i^{*4}}{8}
 \ln\left(\frac{k_{F,i}+\mu_i^*}{m_i^*}\right)\bigg].
\end{split}
\label{eq:fermion_pressure}
\end{equation}

The vector interaction contributes to the energy as 
\begin{equation}
 \varepsilon_{\mathrm{int}}=
 \sum_{i=u,d,s}(g_{i\omega}\omega+g_{i\phi}\phi+g_{i\rho}\rho)n_i,
 \label{eq:vector_energy}
\end{equation}
such that, after vacuum subtraction, the total energy density and pressure are
\begin{align}
 \varepsilon={}&\sum_{i=u,d,s,e,\mu}\varepsilon_i
 +\varepsilon_{\mathrm{int}}
 -(\Lag_{\mathrm{mes}}-\Lag_{\mathrm{vac}}),
 \label{eq:total_energy}\\
 P={}&\sum_{i=u,d,s,e,\mu}P_i
 +(\Lag_{\mathrm{mes}}-\Lag_{\mathrm{vac}}).
 \label{eq:total_pressure}
\end{align}
Here
$\Lag_{\mathrm{mes}}=\Lag_{\mathrm{scal}}+\Lag_{\mathrm{vec}}+
\Lag_{\mathrm{esb}}$, with the individual terms given in
\cref{sec:mesonic_interactions}, and $\Lag=\Lag_q+\Lag_m+\Lag_{\mathrm{mes}}$.

In the unified hadron--quark version of CMF, the auxiliary field $\Phi$ acts as a deconfinement order parameter. Here we hold it fixed and set its potential and fermion couplings to zero because we are studying only the quark sector.  We also disable the baryons.  As a result, there is no explicit $\Phi$ contribution in~\cref{eq:total_energy,eq:total_pressure,eq:nB_def}.

In our calculations, we also include a free gas of leptons with spin degeneracy $\gamma_e=\gamma_\mu=2$. Their thermodynamics is computed from \Cref{eq:fermi_surface,eq:number_density,eq:fermion_energy,eq:fermion_pressure} making $m_i^*=m_i$ and $\mu_i^*=\mu_i$.

\subsection{Matter conditions and self-binding}
\label{sec:matter_conditions}

Throughout this work we consider electrically neutral, beta-equilibrated cold quark matter with electrons and muons, appropriate after neutrinos have
escaped from the star. Weak equilibrium relates the chemical potentials of the different species according to
\begin{equation}
 \mu_d=\mu_s=\mu_u+\mu_e,
 \qquad \mu_\mu=\mu_e,
 \label{eq:beta_equilibrium}
\end{equation}
which is equivalent to setting $\mu_S=0$ and $\mu_e=\mu_\mu=-\mu_Q$ in \Cref{eq:charge_chemical_potential}, while charge neutrality imposes
\begin{equation}
 \sum_{i=u,d,s,e,\mu}Q_i n_i=0.
 \label{eq:charge_neutrality}
\end{equation}
The baryon density is
\begin{equation}\label{eq:nB_def}
 n_B=\frac{n_u+n_d+n_s}{3}.
\end{equation}
The mean-field equations are solved on a grid in $\mu_B$, and the physical solution at each $\mu_B$ is the stable branch identified by the phase-tracking procedure of \texttt{CMF++}~\cite{ReinkePelicer:2026vxt}.

Under these conditions, the energy density at zero temperature can be written as $\varepsilon=-P+\mu_Bn_B$, so that the energy per baryon,
$E/A\equiv\varepsilon/n_B$, obeys
\begin{equation}
P = n_B^2 \frac{d(\varepsilon/n_B)}{dn_B}.
\end{equation}
Self-bound matter is characterized by a minimum of $\varepsilon/n_B$ located at a zero of the pressure at finite density,
\begin{equation}
 P(n_{B,0})=0,\qquad n_{B,0}>0,\qquad
 \left.\frac{dP}{dn_B}\right|_{n_{B,0}}>0,
 \label{eq:self_bound_surface}
\end{equation}
at which point $(E/A)_{P=0}=\mu_{B,0}$. This zero defines the surface of a self-bound star. We retain as strange-star candidates only EoSs that also satisfy the Bodmer--Witten stability window defined in \cref{eq:bodmer_witten}.

\subsection{Linear-vector limit}
\label{sec:linear_vector_limit}

The flavor content of the vector interaction is particularly transparent at $g_4=0$. In this limit each vector field is linear in its source. Using the equations of motion of the vector fields to write the meson fields in terms of the quark densities in Eq.~\eqref{eq:vector_lagrangian} gives
\begin{equation}
\begin{split}
 \varepsilon_V&=\frac{1}{2}\left(\frac{\chi_0}{\chi}\right)^2
 \sum_{i,j=u,d,s}n_i\mathcal{K}_{ij}n_j,\\
 \mathcal{K}_{ij}&=\sum_{M=\omega,\phi,\rho}
 \frac{g_{iM}g_{jM}}{m_M^2}.
\end{split}
 \label{eq:repulsion_matrix}
\end{equation}
With isospin symmetry, the independent isoscalar and isovector contributions are 
\begin{align}
 \mathcal{K}_{ll}&=\frac{g_{u\omega}^2}{m_\omega^2}
                   +\frac{g_{u\phi}^2}{m_\phi^2},&
 \mathcal{K}_{\rho}&=\frac{g_{u\rho}^2}{m_\rho^2},\nonumber\\
 \mathcal{K}_{ls}&=\frac{g_{u\omega}g_{s\omega}}{m_\omega^2}
                   +\frac{g_{u\phi}g_{s\phi}}{m_\phi^2},&
 \mathcal{K}_{ss}&=\frac{g_{s\omega}^2}{m_\omega^2}
                   +\frac{g_{s\phi}^2}{m_\phi^2}.
 \label{eq:repulsion_components}
\end{align}
They reconstruct the flavor matrix through
\begin{align}
 \mathcal{K}_{uu}=\mathcal{K}_{dd}
 &=\mathcal{K}_{ll}+\mathcal{K}_{\rho},&
 \mathcal{K}_{ud}&=\mathcal{K}_{ll}-\mathcal{K}_{\rho},\nonumber\\
 \mathcal{K}_{us}=\mathcal{K}_{ds}&=\mathcal{K}_{ls}.&&
 \label{eq:repulsion_reconstruction}
\end{align}
Defining the total light-quark density $n_l=n_u+n_d$ and the isospin density
$n_3=n_u-n_d$, the vector energy can be written as
\begin{equation}
 \varepsilon_V=\frac{1}{2}\left(\frac{\chi_0}{\chi}\right)^2
 \left[
 \mathcal K_{ll}n_l^2+\mathcal K_\rho n_3^2
 +2\mathcal K_{ls}n_l n_s+\mathcal K_{ss}n_s^2
 \right].
 \label{eq:repulsion_density_channels}
\end{equation}
This form separates the light isoscalar, isovector, light--strange, and strange contributions and will be useful when comparing $ud$ and $uds$
matter. At fixed coupling-mixing angles, all components scale as $|g_q^V|^2$, whereas the ratios $\mathcal{K}_{ss}/\mathcal{K}_{ll}$,
$\mathcal{K}_{ls}/\mathcal{K}_{ll}$, and $\mathcal{K}_{\rho}/\mathcal{K}_{ll}$ characterize the flavor direction.
Parameter sets that generate the same $\mathcal{K}$ therefore produce the same vector interaction when $g_4=0$. Ideal mixing gives 
$\mathcal{K}_{ls}=0$,
$\mathcal{K}_{ss}/\mathcal{K}_{ll}=2m_\omega^2/m_\phi^2$, and
$\mathcal{K}_{\rho}=\mathcal{K}_{ll}$. 
At finite $g_4$, the nonlinear $\omega$--$\phi$ interaction contains additional information and this reduction is no longer exact.

\section{Methodology and numerical workflow}
\label{sec:methods}

The formalism above defines the EoS in terms of the physical quark--meson couplings. Our search uses two reductions of this parameter space. The vacuum
constituent masses replace two scalar-coupling coordinates, and the vector-free EoS supplies a necessary lower bound before the more expensive
vector and stellar calculations are performed.

\subsection{Acceptance criteria}
\label{sec:acceptance_criteria}

After the vector interaction is introduced, a parameterization is accepted as a strange-star candidate only if it satisfies all of the following conditions: 
\begin{enumerate}
 \item the three-flavor calculation has a mechanically stable zero-pressure surface at finite density and satisfies $(E/A)_{uds}<E_{\mathrm{nuc}}$;
 \item two-flavor matter is not absolutely stable, $(E/A)_{ud}>E_{\mathrm{nuc}}$;
 \item the stellar sequence satisfies $M_{\max}\geq1.94\,\Msun$, the two-standard-deviation lower limit from PSR J0740+6620, and $\Lambda_{1.4}\leq800$, the direct low-spin upper limit adopted from GW170817~\cite{Fonseca:2021wxt,LIGOScientific:2017vwq}; and
 \item the neutral, beta-equilibrated EoS is mechanically stable and causal, $0<dP/d\varepsilon\leq1$, from the surface to the central density of the
 maximum-mass stable star.
\end{enumerate}
We also use the more restrictive $\Lambda_{1.4}\leq580$ cut as a sensitivity test~\cite{LIGOScientific:2018cki}.

\subsection{Scalar sector}
\label{sec:scalar_method}

\begin{figure*}[t]
 \centering
 \includegraphics[width=0.98\textwidth]{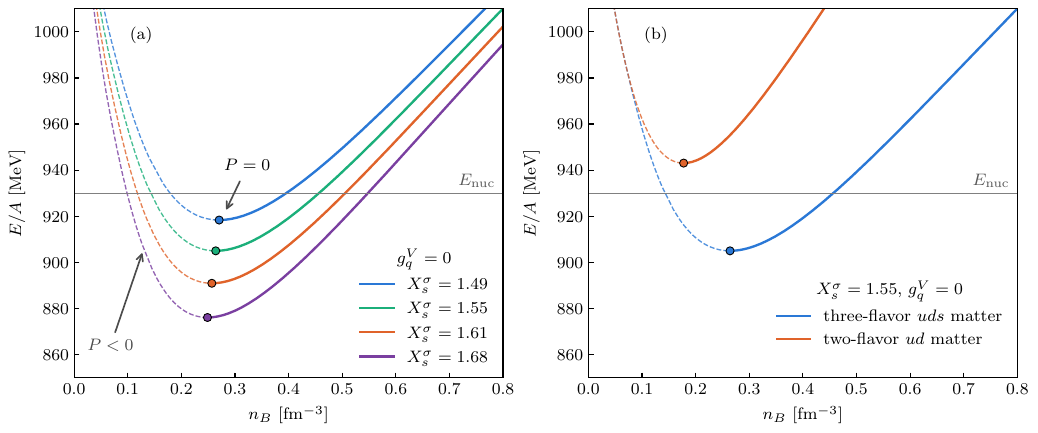}
 \caption{Energy per baryon versus baryon density at vacuum constituent quark masses
 $(M_u,M_s)=(358.2,441.2)\MeV$ and quark vector coupling $g_q^V=0$.
 (a) Three-flavor matter for four values of signed contributions of the
sigma vacuum condensate, $X_s^\sigma$.
 (b) Three- and two-flavor matter at $X_s^\sigma=1.55$.
 Dots mark zero pressure points, solid (dashed) segments have  $P\geq0$ ($P<0$), and the
 horizontal line marks energy per baryon $E_{\mathrm{nuc}}=930\MeV$.}
 \label{fig:self_binding}
\end{figure*}

We take the light quarks in the chiral limit, $m_u^0=m_d^0=0$, and set $m_s^0=95\MeV$. The vacuum constituent masses $M_i\equiv m_i^*(n_B=0)$ then provide a more transparent parametrization of the scalar sector than the variables $(g_{1S}^q,g_{8S}^q,\theta_S)$.  At fixed $\theta_S$, the vacuum masses are linear in the singlet and octet couplings.  Defining
\begin{align}
 a_S&=\frac{\sigma_0\cos\theta_S-\zeta_0\sin\theta_S}{\sqrt{3}},&
 b_S&=\frac{\sigma_0\sin\theta_S+\zeta_0\cos\theta_S}{\sqrt{6}},
\end{align}
we reconstruct the couplings directly from the chosen masses,
\begin{align}
 g_{1S}^q&=\frac{2\widetilde M_u+\widetilde M_s}{3a_S},&
 g_{8S}^q&=\frac{\widetilde M_u-\widetilde M_s}{3b_S},
 \label{eq:scalar_mass_inversion}
\end{align}
where $\widetilde M_i=M_i-m_i^0$.  We exclude the isolated mixing angles at which $a_S$ or $b_S$ vanishes.  Sampling the masses directly ensures that
every retained point satisfies the vacuum-mass requirements by construction. For presentation, the remaining scalar direction is more transparently
expressed through the signed contributions\footnote{The value added by an individual component to a total sum, where the positive or negative sign denotes its relative direction.} of the two vacuum condensates, 
\begin{equation}
 X_i^\sigma=\frac{g_{i\sigma}\sigma_0}{\widetilde M_i},
 \qquad
 X_i^\zeta=\frac{g_{i\zeta}\zeta_0}{\widetilde M_i},
 \qquad
 X_i^\sigma+X_i^\zeta=1,
 \label{eq:scalar_mass_weights}
\end{equation}
where the last equality follows from $\delta_0=0$. These quantities are signed vacuum-mass weights: a value outside $[0,1]$
signals cancellation between the $\sigma$ and $\zeta$ contributions. 

We explore the range
\begin{align}
 280\MeV&\leq M_u=M_d\leq380\MeV,\nonumber\\
 400\MeV&\leq M_s\leq560\MeV,\nonumber\\
 80\MeV&\leq M_s-M_u\leq250\MeV,
 \label{eq:constituent_mass_ranges}
\end{align}
which brackets commonly used constituent-quark masses~\cite{Nambu:1961fr,Schertler:1999xn,Buballa:2003qv}.  Because $\sigma_0<0$, we require $g_{u\sigma}=g_{d\sigma}<0$, so that the $\sigma$ contribution to the light-quark mass has the conventional sign. We do not impose an individual sign on either strange-quark scalar coupling. Instead, we verify explicitly that the strange-quark effective mass remains positive and decreases with density over the range relevant to the stellar sequence.

For each scalar parameterization we first calculate the charge-neutral, beta-equilibrated three-flavor EoS with the vector couplings set to zero. At $g_4=0$, eliminating the linear vector fields gives a non-negative contribution to the energy density. The vector-free surface energy is therefore a lower bound for the linear-vector search. Vector interactions also vanish in the dilute limit and cannot remove a phase whose onset occurs as $n_B\rightarrow0$. We consequently retain only scalar parameterizations whose vector-free EoS has a genuine finite-density minimum satisfying \cref{eq:self_bound_surface} with $E/A<E_{\mathrm{nuc}}$. The two-flavor condition is imposed only after vector interactions are introduced, since the repulsive shift is different in $ud$ and $uds$ matter.

\subsection{Vector sector}
\label{sec:vector_method}

We use the ideal-mixing, $g_4=0$ interaction as a baseline and then change the overall vector strength, the quartic term, and the flavor direction separately.

\paragraph{Overall vector strength.}

At ideal mixing and $g_4=0$, $|g_q^V|$ is the only vector parameter. Along this direction, the two surface energies, $M_{\max}$, and $\Lambda_{1.4}$
increase monotonically with the vector strength. The two-flavor and maximum-mass conditions therefore give lower limits on $|g_q^V|$, while
three-flavor stability gives an upper limit. Scalar parameterizations that produce a dilute two-flavor phase are excluded because the vector fields
vanish at its onset and cannot raise its limiting energy $E/A\simeq3M_u$. The tidal constraint is applied after the stellar sequence is constructed.

\paragraph{Nonlinear vector interaction.}
We retain ideal mixing and vary $g_4$ from 0 to 400. This isolates the self-interaction $[\operatorname{Tr}(V)]^4$ from changes in the flavor structure. The comparison is made for representative scalar parameterizations and vector strengths within and around the accepted region.

\paragraph{Flavor structure.}
To examine the flavor structure, we return to $g_4=0$ and use the repulsion matrix of \cref{sec:linear_vector_limit}. We vary the accessible vector directions while fixing $\mathcal K_{ll}$ to its ideal-mixing value at $|g_q^V|=3.5$ or $4.5$. These values represent two overall repulsion scales within the phenomenologically relevant range of Fig.~\ref{fig:ideal_plane} and allow us to test whether the dependence on vector direction persists as the interaction strength changes. The light isoscalar repulsion is therefore held fixed, while the light--strange, strange--strange, and isovector contributions change together. Because $\mathcal K$ is a Gram matrix, it remains positive semidefinite throughout this comparison. A negative $\mathcal K_{ls}$ reduces the mixed light--strange term without making the total vector energy negative.

\begin{figure*}[t]
 \centering
 \includegraphics[width=0.98\textwidth]{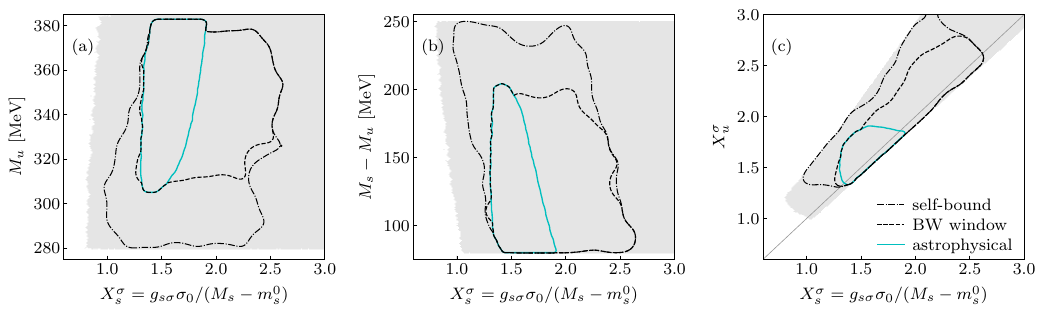}
 \caption{Scalar-sector regions in the $(X_s^\sigma,M_u)$,  $(X_s^\sigma,M_s-M_u)$, and $(X_s^\sigma,X_u^\sigma)$ planes. Gray denotes  the vacuum-mass domain; dash-dotted, dashed, and cyan contours denote,  respectively, vector-free self-bound matter below  $E_{\mathrm{nuc}}$, the Bodmer--Witten window, and the additional cuts  $M_{\max}\geq1.94\,\Msun$ and $\Lambda_{1.4}\leq800$. The diagonal in panel (c) is $X_u^\sigma=X_s^\sigma$.}
 \label{fig:scalar_regions}
\end{figure*}

The repulsion-matrix description is exact only for $g_4=0$. At finite $g_4$, the nonlinear $\omega$--$\phi$ interaction contains information that cannot be
reduced to $\mathcal K$. The quartic and nonideal-mixing calculations are therefore separate extensions of the ideal-mixing baseline, not a combined scan of the full vector parameter space. 

All calculations are performed through the MUSES Calculation Engine~\cite{ReinkePelicer:2025vuh,Jahan:2026hvs}. CMF constructs the charge-neutral, beta-equilibrated EoS, and QLIMR calculates the corresponding mass--radius sequence. We repeat the CMF calculation with the strange quark removed to obtain the two-flavor energy entering the nuclear-stability condition.

\section{Results}
\label{sec:results}

\subsection{Scalar sector}

\subsubsection{Self-binding and the Bodmer--Witten conditions}

A self-bound surface requires a finite-density minimum of $E/A$. The four three-flavor examples in \cref{fig:self_binding}(a) have surface densities of
$0.249$--$0.270\,\mathrm{fm}^{-3}$ and surface energies of $876.1$--$918.4\MeV$. The branch below each minimum has negative pressure and is not realized in an isolated star. The physical branch begins at finite density, in contrast to a gravitationally bound star whose density decreases continuously to zero at its surface.

The Bodmer--Witten condition also requires the corresponding two-flavor phase to remain above the nuclear reference energy. For the example in panel (b), removing the strange quark raises the surface energy from $905.0$ to $943.1\MeV$. Thus $\Delta_{\mathrm{BW}}\equiv(E/A)_{ud}-(E/A)_{uds}=38.1\MeV$, with
$E_{\mathrm{nuc}}$ between the two minima. A positive $\Delta_{\mathrm{BW}}$ alone is not sufficient; the two energies must straddle $E_{\mathrm{nuc}}$. For these vacuum masses, this occurs without vector interactions over $1.45\lesssim X_s^\sigma\lesssim1.61$. The interval changes once vector repulsion is introduced because it affects $ud$ and $uds$ matter differently.

\subsubsection{Allowed scalar-coupling region}

Most scalar couplings allowed by the vacuum masses do not produce absolutely stable three-flavor matter. At $g_4=0$, the vector contribution is non-negative relative to the vector-free solution. The dash-dotted contour in \cref{fig:scalar_regions} is therefore an outer bound for the linear-vector search: scalar parameterizations outside it cannot be made absolutely stable by increasing $|g_q^V|$. The two-flavor and stellar conditions remove a substantial part of the region that remains.

The lower boundary in $M_u$ has a simple origin. At small light-quark vacuum masses, two-flavor matter appears as a dilute constituent-quark gas with an
onset near $\mu_B\simeq3M_u$. Since the vector fields vanish as $n_B\rightarrow0$, vector repulsion cannot shift this onset. Nuclear stability therefore requires approximately $M_u\gtrsim310\MeV$, nearly independently of the vector strength.

The signed vacuum-mass weights of \cref{eq:scalar_mass_weights} make the remaining scalar dependence clearer than the mixing angle. They describe the signed condensate contributions to the constituent masses and are not probabilities or mass fractions. After the Bodmer--Witten and astrophysical conditions are imposed, the accepted region is $1.34\lesssim X_s^\sigma\lesssim1.88$, with $307\MeV\lesssim M_u\lesssim380\MeV$ and $80\MeV\lesssim M_s-M_u\lesssim201\MeV$. It also lies close to $X_u^\sigma=X_s^\sigma$, so the $\sigma$ field contributes with similar signed weights to the light- and strange-quark masses.

All accepted solutions have $X_s^\sigma>1$ and therefore $X_s^\zeta=1-X_s^\sigma<0$. The $\sigma$ contribution to the strange-quark mass is larger than $M_s-m_s^0$ and is partly canceled by the $\zeta$ contribution. The viable scalar sector is therefore not characterized by nearly degenerate vacuum masses or by a strange-quark mass generated mainly by $\zeta$. It instead requires comparable light and strange $\sigma$ weights, together with an oppositely signed $\zeta$ contribution.

\subsection{Ideal vector mixing}

\begin{figure}[t]
 \centering
 \includegraphics[width=\linewidth]{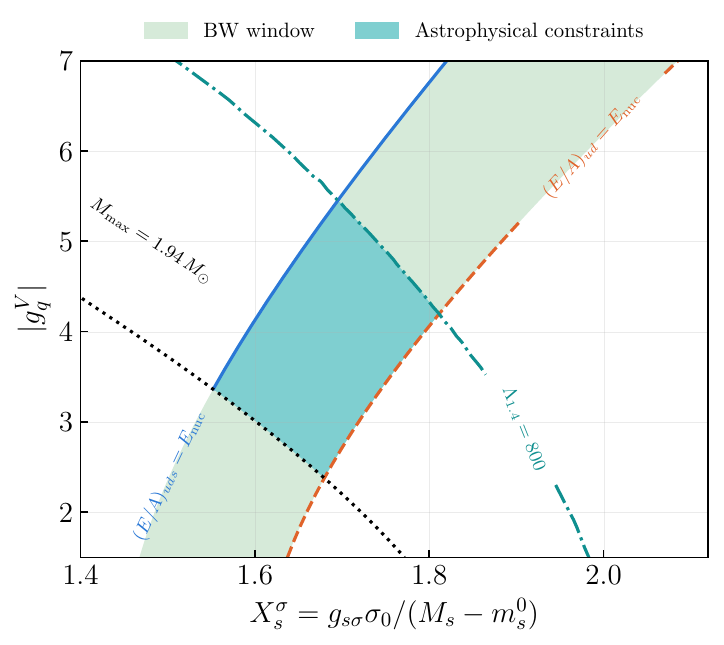}
 \caption{Stability regions in the $(X_s^\sigma,|g_q^V|)$ plane at ideal  vector mixing, $(M_u,M_s)=(358.2,441.2)\MeV$, and $g_4=0$.  Light green marks the Bodmer--Witten window; teal also  satisfies $M_{\max}\geq1.94\,\Msun$ and $\Lambda_{1.4}\leq800$.  The labeled curves mark the four limiting equalities.}
 \label{fig:ideal_plane}
\end{figure}

At fixed scalar couplings, increasing $|g_q^V|$ raises both surface energies and stiffens the high-density EoS. The Bodmer--Witten window opens only if $(E/A)_{ud}$ crosses $E_{\mathrm{nuc}}$ before $(E/A)_{uds}$. Weak repulsion due to a small $|g_q^V|$ therefore fails because two-flavor matter remains absolutely stable, whereas
strong repulsion eventually pushes three-flavor matter above the nuclear reference energy.

\Cref{fig:ideal_plane} shows the resulting band in the $(X_s^\sigma,|g_q^V|)$ plane. Increasing $X_s^\sigma$ lowers the three-flavor surface energy and permits a larger vector coupling before absolute stability is lost. The stellar constraints narrow the band from both sides: too little vector repulsion fails the maximum-mass condition, while too much produces an excessive tidal deformability. The vector strength is therefore restricted to a finite interval even though $M_{\max}$ continues to increase with $|g_q^V|$.

\subsection{Stellar sequences and tidal deformability}

\begin{figure*}[t]
 \centering
 \includegraphics[width=0.98\textwidth]{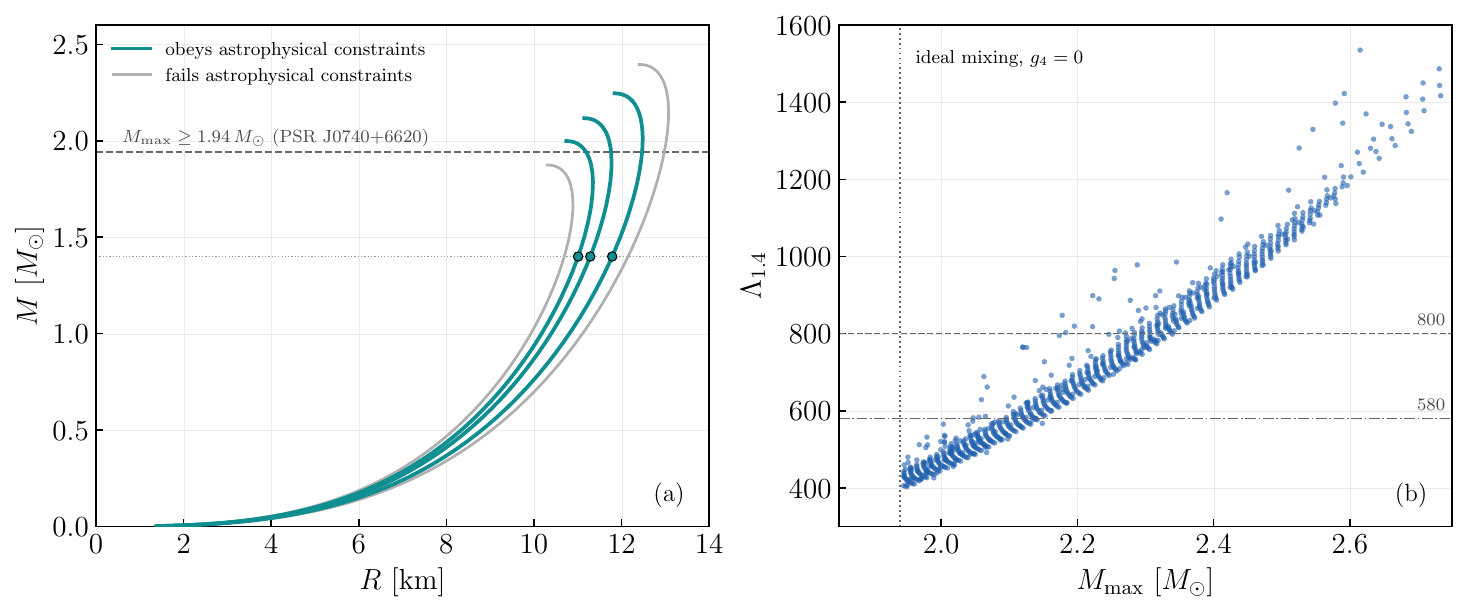}
 \caption{Stellar observables for EoSs satisfying the Bodmer--Witten conditions.
 (a) Five mass--radius sequences from \cref{fig:ideal_plane}; colors indicate
 whether both astrophysical cuts are satisfied, and dots mark $R_{1.4}$ at ideal mixing and $g_4=0$.
 (b) $\Lambda_{1.4}$ versus $M_{\max}$ at ideal mixing and $g_4=0$.
 Reference lines mark $M_{\max}=1.94\,\Msun$ and
 $\Lambda_{1.4}=800,580$.}
 \label{fig:stars}
\end{figure*}

The mass--radius curves in \cref{fig:stars}(a) extend toward small masses and radii, as expected for stars with a self-bound surface and no low-density
gravitationally bound envelope. The accepted examples reach the two-standard-deviation lower mass of PSR J0740+6620 and have radii of roughly 11--12 km at $1.4\,\Msun$. Curves that miss either the mass or tidal condition are included to show the boundaries of the accepted region.

We calculate the quadrupolar tidal deformability with an independent TOV--Hinderer solver~\cite{Hinderer:2007mb}. Since the energy density remains finite at the surface of a self-bound star, the tidal variable must be matched across this discontinuity before the Love number is evaluated. This surface correction is included in every value of $\Lambda$ quoted here~\cite{Postnikov:2010yn,Takatsy:2020bnx}.

The correlation in panel (b) is driven mainly by the vector interaction. Stronger repulsion supports a larger maximum mass, but it also increases the
tidal response. The ideal-mixing EoSs satisfying $M_{\max}\geq1.94\,\Msun$ and $\Lambda_{1.4}\leq800$ have $M_{\max}=1.945$--$2.340\,\Msun$ and
$R_{1.4}=10.82$--$12.06\,\mathrm{km}$. They cross $\Lambda_{1.4}=800$ over $M_{\max}=2.21$--$2.34\,\Msun$, giving an effective upper limit near $2.3\,\Msun$ within the parameter space considered here.

With the more restrictive condition $\Lambda_{1.4}\leq580$, the allowed ranges become $M_{\max}=1.945$--$2.149\,\Msun$ and $R_{1.4}=10.82$--$11.47\,\mathrm{km}$. The pulsar mass and tidal response thus constrain the same vector repulsion from opposite directions: it must be large enough to support a massive star, but not so large that the star becomes too easily deformed.

\subsection{Nonlinear and nonideal vector interactions}

\begin{figure*}[t]
 \centering
 \includegraphics[width=0.98\textwidth]{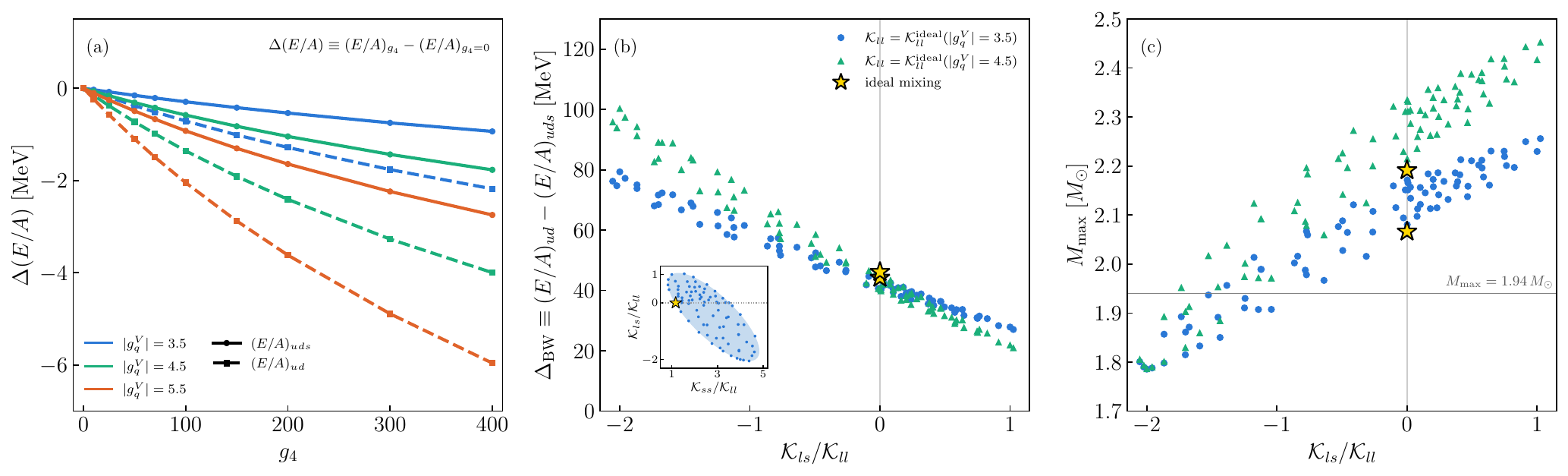}
 \caption{Effects of the quartic coupling and vector flavor direction at $(M_u,M_s)=(358.2,441.2)\MeV$ and $X_s^\sigma=1.68$.  (a) Shifts of $(E/A)_{uds}$ (solid) and $(E/A)_{ud}$ (dashed) relative to  $g_4=0$.  (b) Surface-energy separation $\Delta_{\mathrm{BW}}$ and  (c) $M_{\max}$ versus $\mathcal K_{ls}/\mathcal K_{ll}$ at fixed  $\mathcal K_{ll}$, equal to its ideal-mixing value at $|g_q^V|=3.5$ (circles) or $4.5$ (triangles), with $g_4=0$. Stars and vertical lines mark  ideal mixing. The inset of panel (b) shows the domain in $(\mathcal K_{ss}/\mathcal K_{ll},\mathcal K_{ls}/\mathcal K_{ll})$ generated by varying the singlet--octet vector direction. The shaded region is the entire accessible domain, the points are the directions used in panels (b) and (c), and the star marks ideal mixing.}
 \label{fig:vector_robustness}
\end{figure*}

The quartic term produces a small but systematic change. At fixed quark--vector couplings, increasing $g_4$ from 0 to 400 lowers $(E/A)_{uds}$ by $0.9$--$2.7\MeV$ and $(E/A)_{ud}$ by $2.2$--$6.0\MeV$, as shown in \cref{fig:vector_robustness}(a). The positive quartic interaction limits the growth of $\omega+\phi/\sqrt{2}$ and therefore weakens the repulsion relative to the $g_4=0$ solution. Its effect is smaller in three-flavor matter because the strange contribution partly cancels this field combination. The two-flavor surface energy consequently decreases more than the three-flavor one, slightly reducing the Bodmer--Witten separation.

The same weakening of the vector fields lowers $M_{\max}$ by $0.04$--$0.07\,\Msun$ and $\Lambda_{1.4}$ by 19--50 at $g_4=400$. Thus, over the range considered here, the quartic interaction softens the EoS but does not qualitatively reorganize the stability window.

Changing the vector flavor direction has a larger effect. At $g_4=0$, ideal mixing has $\mathcal K_{ls}=0$, $\mathcal K_{ss}/\mathcal K_{ll}=2m_\omega^2/m_\phi^2\simeq1.17$, and $\mathcal K_\rho/\mathcal K_{ll}=1$. The accessible directions are shown in the inset of panel (b) in~\cref{fig:vector_robustness}.  This is a two-dimensional projection of the accessible vector directions, since \(\mathcal K_\rho/\mathcal K_{ll}\) also varies but is not shown in the inset. Although $\mathcal K_{ls}$ can be negative, $\mathcal K$ remains a positive-semidefinite Gram matrix. A negative $\mathcal K_{ls}$ weakens the light--strange cross term; it does not make the complete vector interaction attractive.

The two surface energies respond differently to this change. In two-flavor matter, $n_s=0$, so $\mathcal K_{ls}$ and $\mathcal K_{ss}$ do not contribute
directly. At fixed $\mathcal K_{ll}$, the remaining dependence comes mainly from $\mathcal K_\rho$. Charge-neutral $ud$ matter has $n_d>n_u$ and a finite isospin density. Along the directions considered here, a more negative $\mathcal K_{ls}$ is accompanied by a larger $\mathcal K_\rho$, which raises the two-flavor surface energy.

Three-flavor matter is closer to isospin symmetry and is less sensitive to $\mathcal K_\rho n_3^2$. It responds instead to the light--strange cross term.
For $\mathcal K_{ls}<0$, the light and strange vector sources partially cancel, lowering the $uds$ surface energy. The increase in $\Delta_{\mathrm{BW}}$ therefore comes from both sides: the $ud$ energy rises while the $uds$ energy falls.

The same cancellation that widens the Bodmer--Witten separation also reduces the high-density stiffness. In nearly flavor-symmetric matter, $n_l\simeq2n_s$ and the isoscalar vector energy is approximately proportional to
\begin{equation}
 \left(4\mathcal K_{ll}+4\mathcal K_{ls}+\mathcal K_{ss}\right)n_s^2.
 \label{eq:uds_vector_combination}
\end{equation}
Near the negative boundary, $\mathcal K_{ls}\simeq-\sqrt{\mathcal K_{ll}\mathcal K_{ss}}$, and this combination becomes small. For the most negative direction considered, its normalized coefficient is $4+4(-2.05)+4.39\simeq0.2$, compared with $4+1.17=5.17$ at ideal mixing. The total vector energy remains non-negative, but most of the repulsion in flavor-mixed matter is cancelled. Positive $\mathcal K_{ls}$ makes the light and strange sources add and has the opposite effect.

Panels (b) and (c) show the resulting tradeoff. At the lower vector strength, $\Delta_{\mathrm{BW}}$ can reach $79.3\MeV$, compared with $44.2\MeV$ at ideal mixing; at the higher strength it reaches $100.4\MeV$, compared with $46.1\MeV$. Once the stellar constraints are imposed, the largest remaining separations are $61.9\MeV$ and $84.0\MeV$, respectively. Still more negative directions widen the stability separation, but remove too much high-density repulsion to support $1.94\,\Msun$.

Along the vector-direction trajectory shown here, $\mathcal K_{ls}$, $\mathcal K_{ss}$, and $\mathcal K_\rho$ vary together. Ideal mixing lies near the balance between surface-energy separation and high-density repulsion. Moving toward nonideal directions widens the separation between the $ud$ and $uds$ surface energies while reducing the stiffness needed to support massive stars. The broader Bodmer--Witten window therefore comes with a lower maximum mass.

\subsection{Representative equations of state}

\begin{figure*}[t]
 \centering
 \includegraphics[width=0.98\textwidth]{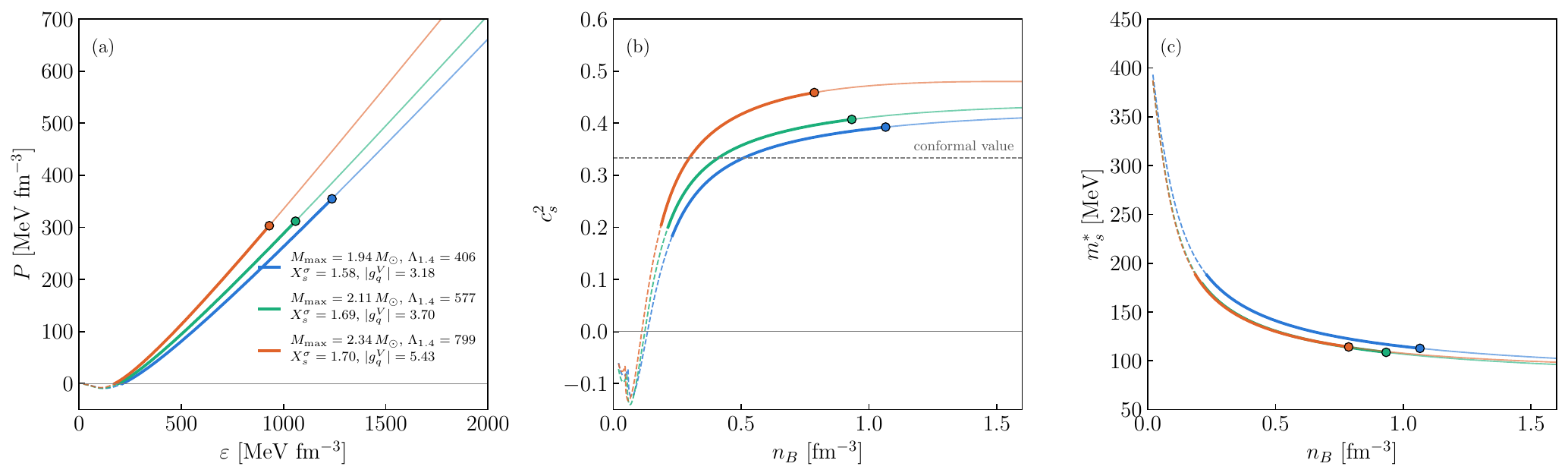}
 \caption{Equation-of-state properties of three accepted models at ideal
 vector mixing and $g_4=0$: (a) pressure, (b) sound speed, and
 (c) strange-quark effective mass. Dashed segments show the homogeneous
 $P<0$ branch, thick solid segments extend from the surface to the center of
 the maximum-mass star, and thin solid segments continue beyond that central
 density. Dots mark the maximum-mass centers. The horizontal dashed line in
 panel (b) marks the conformal value $c_s^2=1/3$.}
 \label{fig:eos_models}
\end{figure*}

The three EoSs in \cref{fig:eos_models} span the accepted ideal-mixing region at fixed vacuum masses. Their maximum masses are $1.94$, $2.11$, and $2.34\,\Msun$, with $\Lambda_{1.4}=406$, 577, and 799, respectively. The pressure curves in panel (a) show the increase in stiffness across this sequence. The thick part of each curve is the density interval realized between the surface and the center of the corresponding maximum-mass star.

The sound speed begins at $c_s^2=0.18$--$0.21$ at the surface and reaches $0.39$, $0.41$, and $0.46$ at the three stellar centers. It crosses the conformal value at $n_B\simeq0.3$--$0.5\,\mathrm{fm}^{-3}$ but remains below the causal limit throughout the stellar branch. The dashed segment with $c_s^2<0$ is the mechanically unstable homogeneous branch below the self-bound surface and is not present inside the star. We have checked that, at high densities, $c_s^2$ asymptotically reaches the conformal limit from above.

The strange-quark effective mass also evolves smoothly, decreasing from $179$--$188\MeV$ at the surface to $109$--$114\MeV$ at the center. Thus the same scalar dynamics that produces self-binding at the surface continues smoothly through the density range relevant to the star, while the vector interaction supplies the stiffness needed at high density.

\section{Conclusions}
\label{sec:conclusions}

In this work, we investigated self-bound three-flavor quark matter and quark stars using exclusively the quark sector of the Chiral Mean-Field (CMF) model. We expressed the scalar and vector quark--meson couplings in terms of flavor-singlet and flavor-octet directions and mapped them onto the physical $\sigma$, $\zeta$, $\delta$, $\omega$, $\phi$, and $\rho$ mean-fields. Because no hadronic phase is included in the present calculation, we disable the baryons and the CMF deconfinement field. Charge neutrality and beta
equilibrium are imposed with a free gas of electrons and muons. All calculations were performed with the open-source \texttt{CMF++} implementation through the MUSES Calculation Engine~\cite{ReinkePelicer:2025vuh,Jahan:2026hvs}. The code data  and software used for this work will be released upon publication. 
We parametrized the scalar couplings through the vacuum constituent quark masses and the signed contributions of the scalar mean-fields. The scalar and vector quark--meson couplings were constructed from flavor-singlet and flavor-octet interactions, while the nonlinear vector sector is governed by the single quartic coupling $g_4$. This structure constrains the independent variation of the interaction channels while preserving the underlying chiral symmetry. For the quartic interaction, we used the RC4 prescription described in \cref{sec:mesonic_interactions}, in which the quadratic vector sector is written in terms of the renormalized fields while the original C4 invariant is retained at fourth order. We assessed the absolute stability of strange quark matter by requiring $(E/A)_{uds}<E_{\mathrm{nuc}}$ and $(E/A)_{ud}>E_{\mathrm{nuc}}$ at zero pressure.

In the scalar sector, the accepted solutions have $1.34\lesssim X_s^\sigma\lesssim1.88$, with $307\MeV\lesssim M_u\lesssim380\MeV$ and $80\MeV\lesssim M_s-M_u\lesssim201\MeV$. The solutions lie close to
$X_u^\sigma\simeq X_s^\sigma$ and have an oppositely signed $\zeta$ contribution, $X_s^\zeta=1-X_s^\sigma<0$. The strange-quark vacuum mass therefore receives a $\sigma$ contribution that is partly canceled by the $\zeta$ contribution. These results show that self-bound strange quark matter does not require nearly degenerate light- and strange-quark vacuum masses.

To better understand the vector parameter space, we first considered ideal mixing at $g_4=0$. With our polar convention, this direction corresponds to $g_{1V}^q=g_{8V}^q=g_q^V/\sqrt{2}$ and $\theta_V=\arctan(1/\sqrt{2})$. At fixed scalar couplings, increasing $|g_q^V|$ raises the zero-pressure energies of both two- and three-flavor matter and stiffens the high-density EoS. Both $M_{\max}$ and $\Lambda_{1.4}$ consequently increase with the vector strength. The EoSs that satisfy the Bodmer--Witten conditions, mechanical stability, causality, $M_{\max}\geq1.94\,\Msun$, and $\Lambda_{1.4}\leq800$ have $M_{\max}=1.945$--$2.340\,\Msun$ and $R_{1.4}=10.82$--$12.06\,\mathrm{km}$. With the more restrictive condition $\Lambda_{1.4}\leq580$, these ranges become $M_{\max}=1.945$--$2.149\,\Msun$ and $R_{1.4}=10.82$--$11.47\,\mathrm{km}$. The pulsar-mass lower bound and tidal-deformability upper bound therefore constrain the vector strength from opposite sides.

We then introduced the quartic vector interaction. At fixed $|g_q^V|$ and ideal mixing, increasing $g_4$ lowers both $(E/A)_{uds}$ and $(E/A)_{ud}$. At $g_4=400$, it also lowers $M_{\max}$ by $0.04$--$0.07\,\Msun$ and $\Lambda_{1.4}$ by 19--50. The quartic interaction therefore produces a modest softening of the EoS and slightly reduces the separation between the two surface energies. At $g_4=0$, changing the vector flavor direction away from ideal mixing has a larger effect. Along the directions studied here, a more negative light--strange matrix element $\mathcal K_{ls}$ is accompanied by a larger isovector element $\mathcal K_\rho$. This raises the two-flavor energy per baryon, while the reduced light--strange cross contribution lowers the three-flavor energy. The resulting increase in the Bodmer--Witten separation is accompanied
by a loss of high-density stiffness and, eventually, by a maximum mass below the observed lower bound.

We have shown that stars composed entirely of self-bound strange quark matter and consistent with current observations can be described within the CMF model, including at ideal vector mixing and $g_4=0$. For the parameters investigated here, the EoS remains mechanically stable and causal throughout the stellar density range. The sound speed exceeds the conformal value $c_s^2=1/3$ in the cores of the more massive stars, reaching at most $c_s^2\simeq0.46$ at their centers. At higher densities it turns over and
decreases toward $1/3$ assymptotically. The present calculation does not include baryons, a dynamical deconfinement field, sea contributions, or color pairing. Including quark pairing may modify both the stability window and the high-density sound speed~\cite{Braun:2022jme,Andersen:2025ezj}, and work along those lines is underway.

\begin{acknowledgments}
This research was supported by the NSF under the MUSES collaboration OAC-2103680.
This research used the Delta advanced computing and data resource which is supported by the National Science Foundation (award OAC--2005572), the US-DOE Nuclear Science Grant No. DE-SC0023861,  and the State of Illinois. Delta is a joint effort of the University of Illinois Urbana-Champaign and its National Center for Supercomputing Applications.
This work used Jetstream2 at Indiana University and Open Storage Network at NCSA through allocation PHY230156 from the Advanced Cyberinfrastructure Coordination Ecosystem: Services \& Support (ACCESS) program \citep{NSFACCESS}, which is supported by National Science Foundation grants \#2138259, \#2138286, \#2138307, \#2137603, and \#2138296.
VD acknowledges support from the U.S. Department of Energy under grant DE-SC0024700, from the National Science Foundation under grants MUSES OAC2103680 and NP3M PHY-2116686, PHY-2621752, PHY-2623480, and from the Simons Foundation under award Pivot Fellow-00016159.

\end{acknowledgments}

\section*{Data availability}
The code and data associated with this work will be made publicly available at the Zenodo repositories~\cite{pelicer_2026_24091453,reinke_pelicer_2026_24949002} soon after journal publication.

\bibliography{sample}

\end{document}